\documentclass[aps, prb, showkeys, superscriptaddress, floatfix, reprint, balancelastpage, raggedbottom]{revtex4-2}

\usepackage{graphicx}
\usepackage{overpic}
\usepackage{color}
\usepackage{amsmath,amssymb}
\usepackage{bm}
\usepackage{upgreek}
\usepackage{hyperref}
\hypersetup
{
	colorlinks=true,
	allcolors=blue,
}

\newcommand{\comment}[1]{}

\newcommand{\x}[1] { \mathrm{#1} }
\newcommand{\di} { \delta I }

\newcommand{\didw} { \frac{\x{d}I}{\x{d}\w} }
\newcommand{\drdw} { \frac{\x{d}R}{\x{d}\w} }
\newcommand{\drdwinline} { \x{d}R / \x{d}\w }

\newcommand{\drrdw} { \frac{\x{d}\rr}{\x{d}\w} }
\newcommand{\drrdwinline} { \x{d}\rr / \x{d}\w }

\newcommand{\wmin} { \w_\x{min} }
\newcommand{\w} { \omega }
\newcommand{\df} { b }

\newcommand{\dit} { I_\x{th} }
\newcommand{\dis} { I_\x{shot} }
\newcommand{\din} { I_\x{noise} }
\newcommand{\rr} { R_\x{ring} }

\newcommand{\wgr} { w_\x{gr} }
\newcommand{\wl} { w_\x{L} }
\newcommand{\vf} { v_\x{F} }
\newcommand{\bext} { B_\x{ext} }

\begin{document}

\title{Modeling and design of rotation sensors based on Sagnac interference in graphene}

\author{Aron W. Cummings}
\email{aron.cummings@icn2.cat}
\affiliation{Catalan Institute of Nanoscience and Nanotechnology (ICN2), CSIC and BIST, Campus UAB, Bellaterra, 08193 Barcelona, Spain}

\author{Grzegorz Hader}
\affiliation{US Army Combat Capabilities Development Command, Armaments Center, Picatinny Arsenal, NJ 07806, USA}

\author{Zitao Tang}
\affiliation{Department of Mechanical Engineering, Stevens Institute of Technology, Hoboken, NJ 07030, USA}

\author{E.H. Yang}
\affiliation{Department of Mechanical Engineering, Stevens Institute of Technology, Hoboken, NJ 07030, USA}


\begin{abstract}
\noindent As an alternative to optical interferometers, matter wave interferometers have been studied for many years for their potential as reliable and sensitive rotation sensors, i.e., gyroscopes. Of particular interest are those that use electron interference as the rotation sensing mechanism, as such systems may be directly integrated into chip-level systems. Here we derive a general expression describing the resolution limit of such electronic gyroscopes, and then apply this expression to quantify the performance of electronic gyroscopes based on graphene. We find that in general, there are considerable material and engineering challenges that must be overcome to use electron interference in graphene for gyroscope applications.
\end{abstract}

\maketitle

\section{Introduction}

Navigation has traditionally relied on a point of reference to determine one's speed and direction of travel in order to establish a known position in time. Early explorers relied on the position of the stars, but today most personal navigation uses the Global Positioning System (GPS). This system is quite accurate under open sky, but can be degraded or denied when satellite signals are blocked by terrain or buildings, or when the receiver is indoors or underground~\cite{gps_accuracy}. These issues are usually a minor inconvenience, but become critical in situations such as disaster relief or medical emergencies.

For this reason, there is a need for personal navigation systems that do not rely exclusively on GPS. Constructed with a combination of accelerometers and gyroscopes, such a system could provide location from a known starting point. This system would ideally be compact, lightweight, low power, robust and highly accurate, making it usable in handheld devices.

The most sensitive navigation-grade gyroscopes in use today are based on the optical Sagnac effect~\cite{Sagnac1913a, Sagnac1913b, Lefevre2022}, wherein a beam of light is split into two counterpropagating paths. Rotational motion modulates the interference between these paths, and thus the resulting output signal will vary as a function of angular velocity. This effect is employed in ring laser and fiber optic gyroscopes, which are used in a variety of modern navigation systems~\cite{Passaro2017, Mahudapathi2025}. One issue with the optical Sagnac effect, however, is that the speed of light is large, such that long optical paths are needed to achieve high sensitivity to rotation. For aerial applications, this results in gyroscopes that are bulkier than what would be desired for handheld navigation~\cite{honeywell_gyroscope, oelabs_gyroscope}. To this end, the development of on-chip optical waveguides for rotation sensing has seen significant advances in recent years, now making navigation-grade devices possible for handheld applications~\cite{Lefevre2022, Arianfard2023, Ai2025, Zawada2025}.

An alternate approach to optical gyroscopes is to employ the Sagnac interference effect with electrons instead of photons. Electrons travel slower than photons, thus requiring a smaller path length to produce a similar response to rotational motion. This could result in devices that are significantly smaller for the same sensitivity. A great deal of theoretical effort has been dedicated to this effect~\cite{Zivkovic2008, Search2009, Dayon2010, Toland2010, Fesh2024, Shtanov2026}, and Sagnac interference has been measured in carbon nanotube loops~\cite{Refael2007}, but its measurement remains elusive in other solid-state platforms. One reason is that despite the reduced size requirements, long phase coherence lengths are still needed to see interference, which is difficult to achieve even in the best laboratory experiments.

For this reason, graphene may serve as a promising material for its use in Sagnac interferometers. Owing to its unique Dirac-like band structure, extremely high mobilities were measured early on~\cite{Bolotin2008}. Additionally, transport in graphene can be further enhanced by encapsulation with an insulating two-dimensional material or by controlling the dielectric environment, yielding ballistic transport over lengths up to nearly 30 $\upmu$m~\cite{Banszerus2016} and carrier mobilities reaching 10 million cm$^2$/V$\cdot$s~\cite{Domaretskiy2025}.

In this paper, we evaluate the prospects of gyroscopes based on Sagnac interference in graphene. We first derive a general expression describing the resolution limit of electronic gyroscopes, which is applicable to any system that uses electron transport to detect rotational motion. We then apply this expression to evaluate the performance of graphene interferometers. Using quantum transport simulations, as well as by analyzing experimental measurements already in the literature, we demonstrate that the conditions required to realize sensitive gyroscopes via quantum interference in graphene are extremely demanding. We discuss these limitations, as well as possible avenues of future exploration.

\section{General sensor performance}

\begin{figure}[tbh]
\includegraphics[width=0.9\columnwidth]{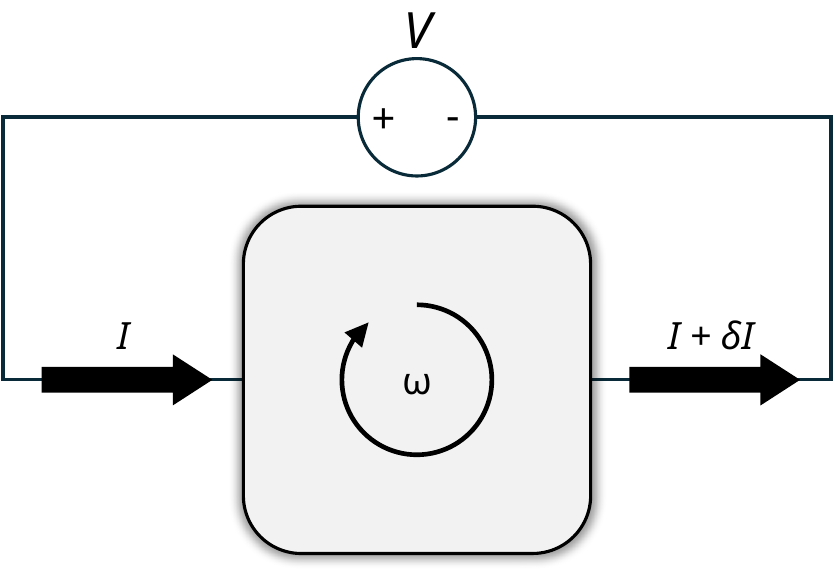}
\caption{Schematic of a general electronic device for rotation sensing. A bias voltage $V$ drives a current $I$ through the sensor. Application of an angular velocity $\w$ then results in a change in current $\di$.}
\label{fig_gyro}
\end{figure}

Figure \ref{fig_gyro} shows a schematic of a generic electronic device for rotation sensing. A bias voltage $V$ is applied across the device, resulting in a current $I$ flowing between its input and output terminals.
Under this bias condition, the goal is to measure a change in current, $\di$, in response to a rotational velocity $\w$. The current through the device is $I = V / R$, where $R$ is the total resistance between the input and output terminals, and thus the response to rotation is
\begin{align}
\di &= \w \cdot \didw = - \w \cdot V \frac{1}{R^2} \drdw ,
\label{eq_di}
\end{align}
where we have assumed small values of $\w$ such that $\x{d}I / \x{d}\w$ remains more or less constant.

To quantify the sensing resolution, we must account for the relevant noise contributions. Here we consider mean-square fluctuations in the current arising from thermal and shot noise, given by
\begin{align}
\dit^2 &= \df \cdot 4 k T / R, \label{eq_th_noise} \\
\dis^2 &= \df \cdot 2e I \cdot F = \df \cdot 2e V / R \cdot F, \label{eq_sh_noise}
\end{align}
where $\df$ is the measurement bandwidth, $k$ is Boltzmann's constant, $T$ is the temperature, $e$ is the elementary charge, and $F$ is the Fano factor, which depends on the transport regime~\cite{Martin1992, Buttiker1992}. The total current noise, $\din^2$, is the sum of these two noise sources.
We note that at the cryogenic temperatures at which electronic interference is typically measured, shot noise can become comparable to or exceed thermal noise at experimentally relevant biases, as determined by $eVF \gtrsim 2kT$.

The signal-to-noise ratio (SNR) of the sensor is
\begin{equation}
\x{SNR} = \frac{\di^2}{\din^2} = \frac{\left| \w \didw \right|^2}{\din^2}.
\end{equation}
Finally, the rotational resolution, or the minimum rotational velocity that is detectable, is given by the value of $\w$ at which the $\x{SNR} = 1$,
\begin{equation}
\wmin = \left. \din \middle/ \didw \right. .
\label{eq_wmin}
\end{equation}
In this study, we will use this minimum detectable rotation as our primary metric for evaluating sensor performance.

Plugging Eqs.~\eqref{eq_di}-\eqref{eq_sh_noise} into Eq.~\eqref{eq_wmin}, we arrive at the following general expression for the minimum detectable rotation,
\begin{equation}
\wmin = \frac{\sqrt{\df (4 k T + 2eVF)}}{V} \cdot R^{3/2} \cdot \left( \drdw \right)^{-1}.
\label{eq_wmin_v}
\end{equation}
Here we see that the minimum detectable rotation is comprised of three factors, from left to right:
\begin{enumerate}
\item An experimental factor that depends on the bias $V$, the measurement bandwidth $\df$, and the temperature $T$. We note that better sensor resolution is obtained for lower $T$ and $\df$, and higher $V$.
\item The total resistance of the sensor, $R$, with lower resistance resulting in better sensor resolution.
\item The response of the sensor to changes in rotational velocity, quantified by the change in total resistance, $\drdwinline$. Higher response corresponds to better sensor resolution.
\end{enumerate}

Before moving on to our analysis of graphene rotation sensors, a couple comments about Eq.~\eqref{eq_wmin_v} are in order. The first is that this expression for sensor resolution is completely general, as the mechanism of rotation detection has not been specified. Indeed, any material or system for which $\drdwinline \ne 0$ may in principle be used as a rotation sensor.

The second comment is that Eq.~\eqref{eq_wmin_v} already presents some problems for sensor optimization. To mimimize $\wmin$, i.e., to improve resolution, one should minimize $R$ while maximizing $\x{d}R / \x{d}\w$. However, one would expect these factors to generally scale together, making optimization of the sensor nontrivial.

\section{Numerical simulations}

Here we outline the numerical simulations we use to examine the performance of rotation sensors based on electron interference in graphene. We describe the electronic properties of graphene using a first-nearest-neighbor tight-binding Hamiltonian~\cite{CastroNeto2009}, $\mathcal{H}_\x{gr}$, and add a term accounting for the effect of rotation, giving the total Hamiltonian
\begin{equation} \label{eq_ham}
\mathcal{H} = \mathcal{H}_\x{gr} + \bm{\w} \cdot \bm{\mathcal{L}},
\end{equation}
where $\bm{\w}$ is the angular velocity and $\bm{\mathcal{L}}$ is the angular momentum operator.

As pointed out many years ago for interferometry experiments, angular rotation can be seen as equivalent to applying a magnetic field $\bm{B}$, with the substitution $e\bm{B} \rightarrow 2m\bm{\w}$, where $m$ is the electron mass~\cite{Sakurai1980}. Assuming that the graphene sensor lies in the $xy$-plane and that rotation is about the $z$-axis, $\bm{\w} = \w \hat{z}$, one can show that the second term in Eq.~\eqref{eq_ham} introduces a vector potential into the Hamiltonian, given by $\bm{A} = m\w (\hat{z} \times \bm{r})$~\cite{Anandan2004, Mueller2006, Bhat2007}. This can then be incorporated into $\mathcal{H}_\x{gr}$ via the standard Peierls substitution~\cite{Bhat2007},
\begin{equation} \label{eq_peierls}
t_{ij} \rightarrow t_{ij} \exp \left(\x{i}\frac{m \w}{\hbar} \int\limits_{\bm{r}_i}^{\bm{r}_j} \left( \hat{z} \times \bm{r} \right) \cdot \x{d} \bm{r} \right),
\end{equation}
where $t_{ij} = -2.7$ eV is the hopping energy between nearest-neighbor carbon atoms, indexed $i$ and $j$, ${\bm{r}_i}$ and ${\bm{r}_j}$ are their respective positions, and $\hbar$ is the reduced Planck constant. This has the same form as the Peierls substitution used when applying a magnetic field. Therefore, when studying the response to rotation, it is equivalent to study the response to a magnetic field and then make the substitution $\w = eB/2m$.
Here we note that for graphene, $m$ is given by the free electron mass~\cite{Fesh2024}.

Beyond the Sagnac term in Eqs.~\eqref{eq_ham}-\eqref{eq_peierls}, which modifies the hopping, there are also contributions to the onsite energy of the Hamiltonian arising from the centrifugal force and $\bm{B} \cdot \bm{\w}$ coupling, plus spin splitting arising from the Mashhoon effect~\cite{Anandan2004, Shtanov2026}.
These are all negligible for the ranges of $r$, $\w$, and $B$ considered here, with the centrifugal energy $<1$ feV, the  $\bm{B} \cdot \bm{\w}$ coupling $<1$ neV, and the Mashhoon spin splitting $<1$ peV.

In our study of graphene rotation sensors we consider ring structures that can take advantage of Sagnac interference, such as that shown in the inset of Fig.~\ref{fig_ring_num}(a). To calculate the magnetoresistance of such structures, we construct the graphene Hamiltonian at a given magnetic field $B$ following Eqs.~\eqref{eq_ham} and \eqref{eq_peierls}, and then build a ring with attached input and output leads. The Hamiltonian and device constructions are carried out with the \textit{pybinding} Python package~\cite{pybinding}.

Next, we use the $kwant$~\cite{Groth2014} simulation package to calculate transport through the ring at a particular carrier density $n$, characterized by the energy $E$. The relation between carrier density and energy is $n = E^2/(\pi \hbar^2 \vf^2)$, where $\vf = 0.9 \times 10^6$ m/s is the Fermi velocity of electrons in graphene~\cite{CastroNeto2009}. The magnetoresistance is
\begin{equation}
R(B,E) = \left[ \frac{2e^2}{h}T(B,E) \right]^{-1},
\end{equation}
where $h$ is the Planck constant and $T(B,E) = \sum_n T_n(B,E)$ is the total transmission between the input and output terminals at a given magnetic field and energy, with $T_n$ the transmission of each contributing mode, determined from the $kwant$ package using the Landauer-Büttiker transport formalism~\cite{Groth2014, Datta1995}.
For the shot noise we calculate the Fano factor, $F = \sum_n T_n(1-T_n) / \sum_n T_n$, which quantifies the suppression of shot noise due to partial transmission and reflection of the transport channels~\cite{Martin1992, Buttiker1992}.
We then convert $R(B,E)$ to $R(\w,E)$ using $\w = eB/2m$, as described above.
Using Eq.~\eqref{eq_wmin_v}, we can then determine the resolution, $\wmin$, of the graphene rotation sensor.

\section{Example Analysis}

\begin{figure}[t]
\includegraphics[width=\columnwidth]{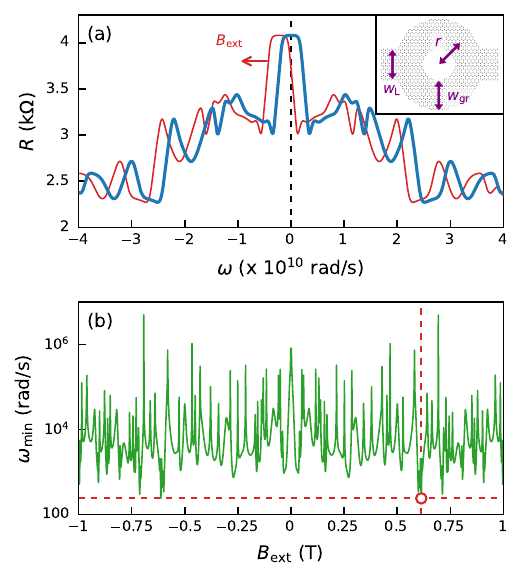}
\caption{(a) Resistance of a graphene ring as a function of rotational velocity $\w$. A schematic of the ring is shown in the inset; for the simulations we have used $r = \wgr = \wl = 100$ nm, and $E = 0.1$ eV, corresponding to a carrier density of $n = 0.9 \times 10^{12}$ cm$^{-2}$. The blue (red) line shows the case without (with) the application of an external magnetic field, highlighting the tunability of the response around $\w = 0$. (b) The corresponding minimum detectable rotation as a function of applied magnetic field. As indicated by the red symbol and marker lines, the best value of $\wmin = 240$ rad/s is obtained at an applied field of $\bext = 0.61$ T.}
\label{fig_ring_num}
\end{figure}

We demonstrate an example of the numerical simulations showing rotation sensing in Fig.~\ref{fig_ring_num}. In panel (a) we plot the dependence of $R$ on $\w$ for the type of ring shown in the inset, with radius $r$, width $\wgr$, and lead width $\wl$ all equal to 100 nm, and $E = 0.1$ eV, corresponding to a carrier density $n = 0.9 \times 10^{12}$ cm$^{-2}$. The resistance, shown as the thick blue curve, exhibits Aharonov-Bohm-like oscillations characteristic of electron interference induced by rotation.

Examination of this curve already reveals one major design challenge that must be considered -- for handheld applications we would like to detect rotations on the order of $\w = 1$ rad/s ($= 0.159$ Hz), but the response to rotation at this scale is extremely small. Indeed, strong variation of $R$ does not occur until reaching very large rotational rates, on the order of $\w = 10^9$ rad/s. Another issue is that $R$ is symmetric around $\w = 0$, and thus this sensor is unable to distinguish clockwise ($\w < 0$) and counterclockwise ($\w > 0$) rotation.

Fortunately, these issues can be overcome if we apply a magnetic field perpendicular to the graphene ring. Because rotation and magnetic field are equivalent, this will shift $R$ along the $\w$-axis, allowing one to tune the sensor to a more optimal operating point. This is shown by the thin red curve in Fig.~\ref{fig_ring_num}, where we have applied, as an example, an external magnetic field of $\bext = 25$ mT. Here we see that $R$ now has a larger gradient around $\w = 0$, leading to better sensor resolution and also allowing one to distinguish clockwise and counterclockwise rotation.

Thus, the performance of the graphene sensor around $\w = 0$ can be tuned with an external magnetic field by shifting the response to an optimal operating point. In Fig.~\ref{fig_ring_num}(b), we use Eq.~\eqref{eq_wmin_v} to plot the minimum detectable rotation as a function of external magnetic field. Here we have assumed $\df = 10$ Hz, $T = 0.3$ K, and $V = 100$ mV. The sensor performance varies dramatically with magnetic field, owing to the interference-induced oscillations in $R$. However, with this plot we can identify the optimal operating point of this sensor. As indicated by the red symbol and marker lines, this happens at an external magnetic field of $\bext = 0.61$ T, where the minimum detectable rotation reaches a value of $\wmin = 240$ rad/s.

Following the example presented in Fig.~\ref{fig_ring_num}, we can identify two major design challenges that arise when trying to use graphene interferometers as rotation sensors. The first is the magnitude of rotational rates that can be detected. As shown in Fig.~\ref{fig_ring_num}(b), most values of $\wmin$ lie between $10^3 - 10^6$ rad/s, with an optimal value of $240$ rad/s. This is very far from what would be needed for navigation applications. The primary reason for this can be seen in the expression for the Sagnac phase, $\phi_\x{Sagnac} = 2m\pi r^2\w/\hbar$~\cite{Toland2010}. In this expression, the phase is proportional to the mass of the carrier, $m$, which for electrons is small. Sensitive rotation sensors have indeed been demonstrated using beams of heavy atoms~\cite{Gustavson1997, Gustavson2000}, but the realization of such a system in electron interferometers remains a fundamental challenge. In subsequent sections, we will explore approaches to enhance the Sagnac effect in graphene, and offer commentary on the overall feasibility of building a rotation sensor using this effect with electrons.

The second design challenge that arises is the need to apply an external magnetic field, as demonstrated in Fig.~\ref{fig_ring_num}(a). Such a magnetic field must be precisely tuned to achieve the optimal response, and its exact value may vary from ring to ring. This would require either extremely tight sample uniformity, or the ability to precisely tune the on-chip magnetic field that is applied to the gyroscope. Localized magnetic fields could be applied to each ring through layering of 2D magnetic materials, whose magnetization could in principle be tuned \textit{in situ} via a local gate~\cite{Jiang2018a, Huang2018, Jiang2018b, Fu2020, Zhang2025}. Shielding would also be required to avoid interaction with the Earth's magnetic field. Self-magnetization arising from Oersted fields, which would be on the order of tens of $\upmu$T, may also play a role in determining the optimal operating point. Other approaches have been proposed to get around the need for external magnetic fields~\cite{Search2009, Dayon2010, Toland2010}, but as we discuss in Sec.~\ref{sec_bfield} below, such approaches will not work.

\section{Design challenges}

In this section, we look in more detail at the two major design challenges introduced above -- poor sensor resolution and the need for an external magnetic field -- and examine strategies for overcoming them.

\subsection{Ring optimization}

As illustrated in Fig.~\ref{fig_ring_num}, the sensor resolution of a particular graphene ring is several orders of magnitude away from being practical for handheld applications. In this section we discuss approaches for improving the sensing resolution of individual graphene rings, and comment on the feasibility of doing so.

In the search for an optimal graphene ring, there are a number of parameters that may be varied. The lead width $\wl$ and the graphene width $\wgr$, in concert with the carrier density, $n$, determine the number of electronic modes that contribute to transport through the ring. More modes (i.e., wider $\wl$ and $\wgr$ and higher $n$) will result in a lower total resistance $R$, which may improve sensor resolution. On the other hand, fewer modes may result in a higher sensitivity of transport to changes in rotation, leading to higher $\x{d}R / \x{d}\w$. Finally, since $\phi_\x{Sagnac} = 2m\pi r^2\w/\hbar$~\cite{Toland2010}, a larger radius $r$ may also lead to improved resolution.

\begin{figure}[t]
\includegraphics[width=\columnwidth]{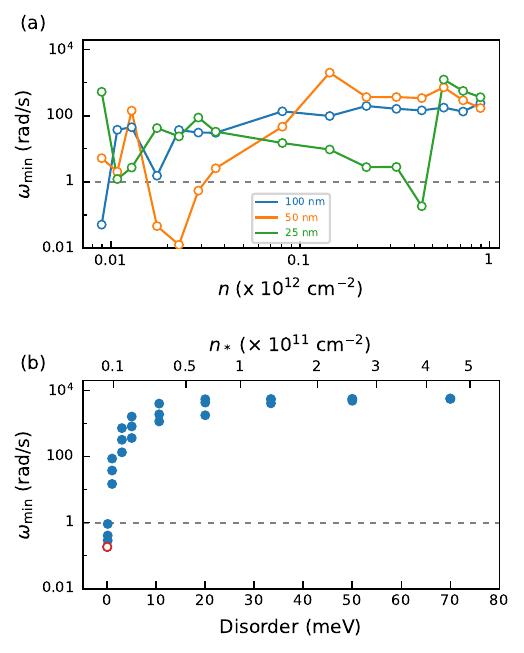}
\caption{(a) Minimum detectable rotation of three rings with different graphene and lead width as a function of carrier density. In each case the ring radius is 100 nm. (b) Dependence of minimum detectable rotation on disorder strength for the 25-nm-wide ring at a carrier density of $n \approx 4.4 \times 10^{11}$ cm$^{-2}$. The upper $x$-axis shows the residual carrier density corresponding to the disorder strength.}
\label{fig_ring_opt_n}
\end{figure}

First we examine the impact of carrier density in the ring we considered above, with $r = \wgr = \wl = 100$ nm, as well as two other ring configurations with $r = 100$ nm and $\wgr = \wl = 50$ and $25$ nm. In Fig.~\ref{fig_ring_opt_n}(a) we show the optimal $\wmin$ of these rings as a function of carrier density. Although the results are noisy, we see that at sufficiently low density one can achive excellent sensing resolution, with $\wmin$ reaching below 1 rad/s (indicated by the gray dashed line). At these densities only one transport mode is occupied, leading to better resolution as discussed above. However, the carrier densities needed to achieve such values of $\wmin$ are low, just a few $10^{11}$ cm$^{-2}$ for the 25-nm-wide ring and around $10^{10}$ cm$^{-2}$ for the 50- and 100-nm rings. At these carrier densities, even a small amount of disorder induced by interaction with the substrate should have a detrimental impact.

This is shown explicitly in Fig.~\ref{fig_ring_opt_n}(b), where we consider the case of the 25-nm-wide ring at $n \approx 4.4 \times 10^{11}$ cm$^{-2}$, for which $\wmin \approx 0.2$ rad/s in the absence of disorder (shown as the open red symbol). However, as soon as we include a small amount of disorder (just a few meV), $\wmin$ increases dramatically, up to several thousand rad/s. Here we have used a generic Anderson disorder, with the disorder strength indicated on the $x$-axis. The upper $x$-axis shows the residual carrier density $n_*$ corresponding to the disorder strength. As seen in Fig.~\ref{fig_ring_opt_n}(b), $n_* = 10^{10}$ cm$^{-2}$ is already sufficient to wash out the good sensing performance. This value of $n_*$ is similar to what is typically found in high-mobility hBN-encapsulated graphene. Therefore, the improvements in sensor performance that are made by reducing carrier density are easily washed out by the small amount of disorder present in today's high-quality graphene devices. However, recent work has demonstrated that dielectric screening by a nearby ($\approx 1$ nm) graphite gate can suppress electrostatic fluctuations in graphene to below $1$ meV ($n_* < 10^8$ cm$^{-2}$), leading to charge mobility greater than $10^7$ cm$^2$/V-s~\cite{Domaretskiy2025}. Thus, such an approach may be promising for reaching the conditions needed to achieve good rotation sensing in single graphene rings.

\begin{figure}[t]
\includegraphics[width=\columnwidth]{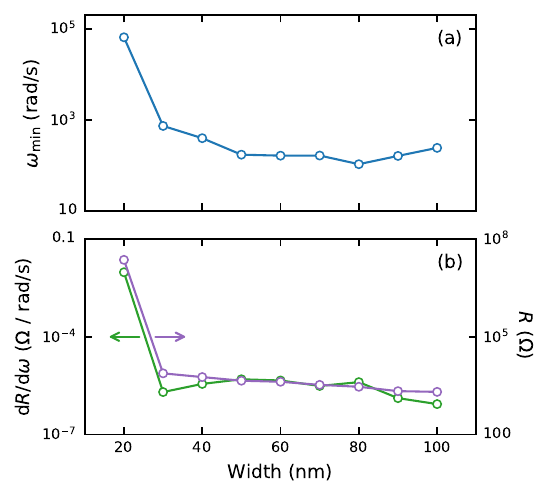}
\caption{(a) Minimum detectable rotation of a 100-nm-radius ring as a function of graphene width ($\wl = \wgr$), at $E = 0.1$ eV ($n = 0.9 \times 10^{12}$ cm$^{-2}$). (b) The corresponding sensitivity (green curve, left axis) and resistance (purple curve, right axis). }
\label{fig_ring_opt_w}
\end{figure}

Next we examine the impact of the graphene width by varying $\wl$ and $\wgr$ together while keeping $r = 100$ nm and $E = 0.1$ eV ($n = 0.9 \times 10^{12}$ cm$^{-2}$). The minimum detectable rotation is shown in Fig.~\ref{fig_ring_opt_w}(a). Here we see that reducing the width appears to have no positive impact on the sensing performance of the graphene ring, and it actually gets worse for narrow widths. The reason for this is shown in Fig.~\ref{fig_ring_opt_w}(b), where we plot the sensitivity of the ring (green curve) on the left $y$-axis and the resistance (purple curve) on the right $y$-axis, both at the point of optimal $\wmin$. Here we see that for small widths, improvements in $\drdwinline$ are counteracted by an increase in $R$, actually leading to worse performance at  narrow graphene widths. At larger widths, both $\drdwinline$ and $R$ remain relatively constant, indicating that at higher carrier densities, where many modes are occupied, changes in ribbon width don't make an appreciable difference. This can also be seen at the higher carrier densities in Fig.~\ref{fig_ring_opt_n}(a), where $\wmin$ becomes relatively insensitive to carrier density.

\begin{figure}[tbh]
	\includegraphics[width=\columnwidth]{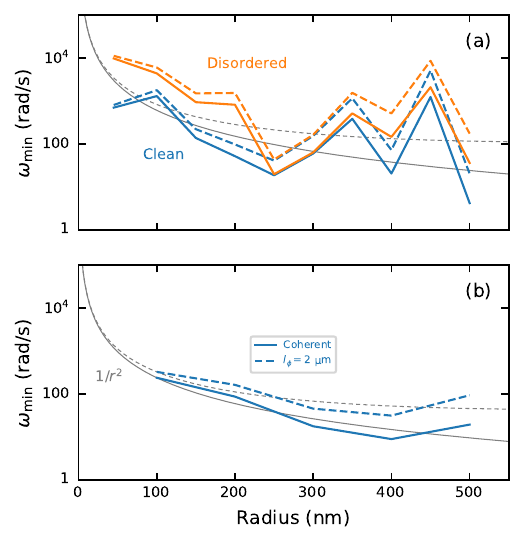}
	\caption{Scaling of minimum detectable rotation with ring radius. (a) Scaling for a single-moded ring with $\wl = 17.23$ nm, $\wgr = 7.9$ nm, and $E = 0.0586$ eV ($n = 0.3 \times 10^{12}$ cm$^{-2}$). The blue solid line shows the clean case and the orange solid line shows the case with weak Anderson disorder (10 meV). The thin gray line shows $1/r^2$ scaling, and the dashed lines show the impact of decoherence, with a dephasing length of $l_\phi = 2$ $\upmu$m. (b) The same for a ring with $\wl = \wgr = 100$ nm and $E = 0.1$ eV ($n = 0.9 \times 10^{12}$ cm$^{-2}$).}
	\label{fig_ring_opt_r}
\end{figure}

Beyond the width and the carrier density, one may also change the ring radius. As the Sagnac phase is proportional to the ring area, one may expect that the detectable rotation would improve quadratically with increasing ring radius. We examine this behavior in Fig.~\ref{fig_ring_opt_r}. In panel (a) we consider a single-moded ring with $\wl = 17.23$ nm, $\wgr = 7.9$ nm, and $E = 0.0586$ eV, which was studied in Ref.~\citenum{Mrenca2016} for its Aharonov-Bohm oscillations. As can be seen, the performance of the rotation sensor based on this ring does generally improve quadratically with increasing radius, with this scaling indicated by the thin gray line. The solid blue curve shows the case without disorder, while the solid orange curve considers weak disorder typical of graphene encapsulated in hBN. While the presence of disorder degrades the sensor performance by a factor of $\sim$10, the quadratic improvement with radius remains. In panel (b) we consider the more easily fabricatable ring with $\wl = \wgr = 100$ nm at $E = 0.1$ eV. In the clean case, this ring also exhibits $1/r^2$ improvement, reaching $\wmin = 9$ rad/s at $r = 400$ nm. Meanwhile, the presence of weak disorder has minimal impact on the sensor resolution (not shown as it overlaps with the disorder-free case), as the Fermi energy is much larger than the disorder strength.

Thus, increasing the ring radius appears to be a viable approach to improving sensor performance. However, up to now this analysis has ignored the impact of decoherence on sensor performance. As these sensors depend on quantum interference, the electron path length from input to output must be smaller than the graphene dephasing length. To roughly account for this, we suppress the magnitude of the interference-induced oscillations by a factor of $\exp(-2\pi r/l_\phi)$, where $l_\phi$ is the dephasing length. This is shown as the dashed lines in Fig.~\ref{fig_ring_opt_r}, where we have let $l_\phi = 2$ $\upmu$m, a value found in high-quality measurements of AB oscillations in graphene~\cite{Dauber2017, Iwakiri2022}. As shown here, the inclusion of dephasing degrades the sensing resolution; at $r = 400$ nm, this increases $\wmin$ from $9 \to 32$ rad/s. We also see that the improvement of $\wmin$ starts to saturate with increasing radius, as $r$ approaches $l_\phi$. In general, the relationship $\wmin \propto 1/r^2 \cdot \exp(2\pi r/l_\phi)$ has a minimum value at $r = l_\phi/\pi$, after which it begins to increase again. Thus, the decoherence length sets a lower bound on the value of $\wmin$ that can be reached by increasing the ring radius.

Here we summarize the main results regarding the optimization of individual rings, and comment on the viability of doing so. First, excellent sensing performance can be obtained at low carrier densities, but this is washed away by small amounts of disorder. In general, staying at larger carrier densities is a way to avoid strong dependence of ring performance on disorder, which is not optimal for sensing performance but may be advantageous for reducing device-to-device variability. Second, reducing the graphene width does not appear to be helpful, as improvements in sensitivity ($\drdwinline$) are counteracted by an increase in resistance. Finally, increasing the radius of the ring appears to be a universally viable approach to improving sensor performance. However, such gains are suppressed by decoherence and can only be realized up to a radius of $r = l_\phi / \pi$. For the value of $l_\phi \approx 2$ $\upmu$m found in high-quality measurements of AB oscillations in graphene, this limits the ring radius to $r < 640$ nm. Scaling the radius from $100$ nm up to this value improves $\wmin$ by a factor of $13$.

\subsection{Sensor arrays}

\begin{figure}[tbh]
	\includegraphics[width=\columnwidth]{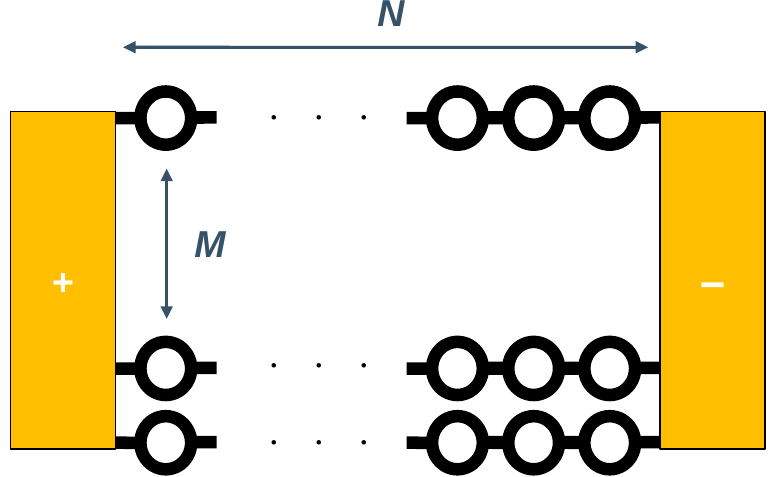}
	\caption{Schematic of a graphene rotation sensor array, with $N$ rings in series and $M$ in parallel.}
	\label{fig_array}
\end{figure}

Beyond optimizing the rings themselves, we may also attempt to improve the performance of the gyroscope by considering an array of rings~\cite{Search2009, Dayon2010, Toland2010}, as illustrated in Fig.~\ref{fig_array}. Cascading $N$ rings in series will improve the response to rotation, $\x{d}R / \x{d}\w \rightarrow N \cdot \x{d}R / \x{d}\w$, but at the cost of increased total resistance $R \rightarrow NR$. Meanwhile, connecting $M$ rings in parallel will reduce the resistance by a factor $M$, but will similarly reduce the rotational response.
Overall, the minimum detectable rotation of such an array becomes
\begin{equation}
\wmin = \sqrt{\frac{N}{M}} \cdot \frac{\sqrt{\df (4 k T + 2eVF)}}{V} \cdot \rr^{3/2} \cdot \left( \drrdw \right)^{-1},
\label{eq_wmin_array}
\end{equation}
where $M$ ($N$) is the total number of rings connected in parallel (in series), $\drrdwinline$ is the average response to rotation of each ring in the array, and $\rr$ is the average resistance of an individual ring.

Equation~\eqref{eq_wmin_array} indicates that connecting rings in series is detrimental to sensor performance, while connecting $M$ rings in parallel will improve sensor resolution by a factor of $\sqrt{M}$. However, this improvement comes at the cost of increased power consumption -- in the current-sensing mode we are considering here, increasing the number of rings will increase the power consumption by a factor of $M$, since we are now applying a fixed bias $V$ across $M$ parallel rings instead of across one ($P = IV \rightarrow M\cdot IV$).

The scaling of sensor resolution with $\sqrt{M}$ is also unfavorably slow. For example, for the ring of Fig.~\ref{fig_ring_num}, reaching $\wmin = 1$ rad/s would require an array of $M \approx 58\,000$ rings. This would correspond to a total current of $I \approx 3$ A flowing through the sensor, with a power consumption of $P \approx 0.3$ W.

Instead of a fixed voltage $V$, handheld (battery-powered) applications may require the sensor to operate under a fixed power restriction $P$. With this in mind, Eq.~\eqref{eq_wmin_array} can be rewritten as
\begin{equation}
	\wmin = \frac{\sqrt{ \df \left( 4kT + 2e\sqrt{\frac{N}{M} \rr P} F \right)}}{\sqrt{P}} 
	\cdot \rr \cdot \left( \drrdw \right)^{-1},
	\label{eq_wmin_array_power}
\end{equation}
where we have used the substitution $P = V^2/R = V^2/(\frac{N}{M} \rr)$. Equation~\eqref{eq_wmin_array_power} shows that the sensor resolution is improved by increasing the power consumption of the sensor; $\wmin \propto P^{-1/2}$ when thermal noise dominates and $\wmin \propto P^{-1/4}$ when shot noise dominates. Additionally, adding more rings in parallel can improve the resolution by reducing the shot noise, up until reaching the condition $2e\sqrt{\frac{N}{M} \rr P} F = 4kT$. Beyond this, the thermal noise dominates and no further improvements are seen. For the 100-nm ring considered in Fig.~\ref{fig_ring_num} and assuming $P \le 1$ mW at $T = 0.3$ K, shot noise always dominates (for $M \lesssim 10^9$).
However, to remain below the power budget, a maximum of $M = 200$ rings can be connected in parallel, thus reducing $\wmin$ from $240$ rad/s for a single ring down to $17$ rad/s for the parallel configuration.

\subsection{Avoiding magnetic fields}
\label{sec_bfield}

Beyond exhibiting poor resolution, graphene Sagnac sensors also suffer from the requirement that they must be biased by an external magnetic field, and this magnetic field must be precisely tuned, as illustrated in Fig.~\ref{fig_ring_num}(b). This is because the resistance of the sensor is symmetric with respect to rotation direction, such that $\drdwinline = 0$ at $\w = 0$. It has been proposed that by aligning the input and output leads in a configuration other than $180^\circ$, the different path lengths will result in a shift of the magnetoresistance curve, similar to applying a magnetic field~\cite{Search2009, Dayon2010, Toland2010}. However, this argument requires revision.
In a multiterminal device, the reciprocity relations for transport require that $T_{ij}(B) = T_{ji}(-B)$, where $T_{ij}$ is the transmission between terminals $i$ and $j$~\cite{Datta1995}. In a two-terminal device in the linear-response regime, current conservation and unitarity require $T_{12}(B) = T_{21}(B)$, and thus $T_{12}(B) = T_{12}(-B)$. In other words, the resistance of \textit{any} two-terminal device in linear response will be symmetric with respect to magnetic field.
This symmetry likewise implies $R(\w) = R(-\w)$, and therefore $\drdwinline = 0$ at $\w=0$.

\begin{figure}[t]
	\begin{overpic}[width=\columnwidth]{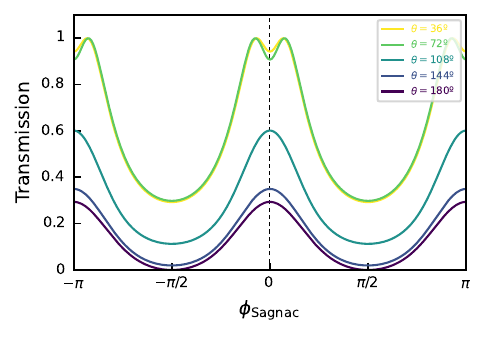}
		\put(21.5,47){\includegraphics[width=0.3\columnwidth]{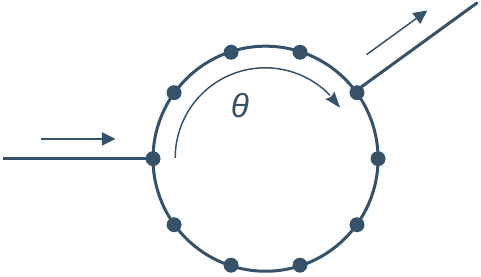}}
	\end{overpic}
	\caption{Transmission through a 1D ring as a function of Sagnac phase. As shown schematically in the inset, each curve represents a different orientation between the input and output leads, highlighting that two-terminal transport is always symmetric around $\w = 0$.}
	\label{fig_1d_ring}
\end{figure}

We verify this by considering transport through a 1D wire, where the input and output leads are oriented at varying angles with respect to one another, see the inset of Fig.~\ref{fig_1d_ring}. As shown in the main panel, the response to Sagnac phase, and thus the response to rotation, is always symmetric around zero. Therefore, an external magnetic field will be required for any two-terminal rotation sensor.

\section{Experimental results}

Following the above analysis, we now consider a few examples of high-quality measurements of Aharonov-Bohm oscillations in graphene, and how these would translate to rotation sensing. In the first example, Dauber et al.\ measured an hBN-encapsulated graphene ring with $r = 580$ nm and $\wgr = 350$ nm, and saw conductance oscillations of $G \approx 5.9 \pm 0.02$ $e^2/h$ at low magnetic fields, and $G \approx 1.4 \pm 0.02$ $e^2/h$ at high magnetic fields~\cite{Dauber2017}. Applying Eq.~\eqref{eq_wmin_v} to their data, and using the same parameters as above, we find $\wmin \approx 6000$ rad/s in the low-field regime and $\wmin \approx 3000$ rad/s for $\bext \approx 4.1$ T.

To avoid edge roughness that can arise from etching of graphene, Iwakiri et al.\ used electrostatic gating to define a ring in hBN-encapsulated bilayer graphene (BLG)~\cite{Iwakiri2022}. Their ring-shaped gate had dimensions $r = 540$ nm and $\wgr = 80$ nm, with the actual value of $\wgr$ in the BLG expected to be slightly larger due to fringe field effects. This device was especially clean, with mobilities reaching $400\,000$ cm$^2$/V-s and mean free paths in the range of $3-15$ $\upmu$m. This led to conductance oscillations of $G \approx 21 \pm 0.1$ $e^2/h$. Even so, applying Eq.~\eqref{eq_wmin_v} leads to $\wmin \approx 2600$ rad/s.

Finally, we examine recent measurements of AB oscillations in CVD-grown graphene at an elevated temperature, $T = 4$ K~\cite{Tang2023}. In a ring with $r = 400$ nm and $\wgr = 400$ nm, at high fields they found conductance oscillations of $G \approx 1.5 \pm 0.05$ $e^2/h$. Using Eq.~\eqref{eq_wmin_v}, this yields $\wmin \approx 2600$ rad/s. All of these results indicate that, even for state-of-the-art measurements of quantum interference in graphene, a great deal of effort remains to make such systems viable for rotation sensing.

\section{Summary and outlook}

In this work, we have evaluated the potential of exploiting Sagnac interference in graphene as a means of detecting rotation. We have found that in general such sensors exhibit poor resolution, several orders of magnitude worse than what is needed for GPS-free navigation. This arises primarily from the fact that electrons are very light, and thus exhibit relatively little Sagnac phase shift when in a rotating reference frame.

Attempts to enhance the resolution of graphene rings have revealed two possible approaches -- reducing the carrier density and increasing the ring radius. Very good sensor resolution ($\wmin < 0.1$ rad/s) can be achieved at low carrier densities, but this is washed out by the levels of disorder found in standard graphene devices. However, recent demonstrations of enhanced electronic performance in dielectrically-screened graphene may be a promising route forward~\cite{Domaretskiy2025}. Meanwhile, sensor performance tends to be immune to disorder at sufficiently high carrier density, which is beneficial for suppressing device-to-device variability.

Improvements in sensor resolution can be readily achieved by increasing the ring radius, but this is limited by the dephasing length of graphene, $l_\phi$, such that $\wmin \propto 1/r^2 \cdot \exp(2\pi R / l_\phi)$. Assuming $l_\phi \approx 2$ $\upmu$m~\cite{Dauber2017, Iwakiri2022}, this limits the radius to $r < 640$ nm. Additionally, larger ring radius requires tighter magnetic field control to bias the sensor to its optimal operating point.

Using sensor arrays to boost resolution can work, but this comes at the cost of increased power consumption. Assuming a fixed power budget of $1$ mW, connecting a few hundred sensors in parallel can improve the resolution by a factor of $10$$\times$ to $20$$\times$, but no further gains can be realized beyond this.
In the idealized scenarios we have been considering here, we predict that a ring with dimensions $\wgr = \wl = 100$ nm and a radius of $r = 400$ nm, at a carrier density of $n = 0.9 \times 10^{12}$ cm$^{-2 }$, with a mean free path greater than $2.5$ $\upmu$m, a decoherence length $l_\phi = 2$ $\upmu$m, and a power budget $P = 1$ mW can achieve a minimum detectable rotation of $\wmin = 1.7$ rad/s by cascading $350$ rings in parallel. Such a device would need to be biased to $\bext = 62.3$ mT, within a margin of error of approximately $\pm 0.1$ mT to keep the resolution of the array to $\wmin < 10$ rad/s.

This result reiterates the point that a precisely tunable magnetic field is required to bias the sensor to its optimal operating point. This is a requirement for any two-terminal device operating under the principle shown in Fig.~\ref{fig_gyro}, and if we are considering an array of rings, each ring may need to be individually biased to achieve optimal performance.
Shielding from stray magnetic fields will also be required, as will accounting for stray Oersted fields during operation.
Finally, to highlight the gains that must be made on the experimental side, to achieve a rotation resolution of 1 rad/s, one would need a sensor capable of detecting magnetic fields of 10 pT. The best magnetic field sensor measured to date in graphene has reached $50$ nT/$\sqrt{\x{Hz}}$~\cite{Dauber2015}, indicating a great deal of effort remains for the design of rotation sensors based on magnetoresistance in graphene.

\begin{acknowledgments}
Research was sponsored by the U.S.\ Army and was accomplished under Grant Number W911NF-24-1-0229.
The views and conclusions contained in this document are those of the authors and should not be interpreted as representing the official policies, either expressed or implied, of the U.S.\ Army or the U.S.\ Government.
The U.S.\ Government is authorized to reproduce and distribute reprints for Government purposes  notwithstanding any copyright notation herein.
AWC acknowledges support from Project PID2025-170043NB-I00, funded by MICIU/AEI/10.13039/501100011033 and by ERDF, EU.
ICN2 is funded by the CERCA programme / Generalitat de Catalunya, and is supported by the Severo Ochoa Centres of Excellence programme, Grant CEX2021-001214-S, funded by MCIU/AEI/10.13039.501100011033.
\end{acknowledgments}

\bibliography{manuscript_graphene_gyroscope}

\end{document}